\documentclass[a4paper,11pt]{article}
\usepackage[margin=1in]{geometry}
\usepackage{amsmath,amsthm,amssymb}
\usepackage{tikz,enumitem,enumerate}
\usepackage{hyperref}
\hypersetup{
  colorlinks=true,
  citecolor=blue,
  linkcolor=black,
  filecolor=magenta,
  urlcolor=cyan
}

\newtheorem{theorem}{Theorem}

\newtheorem{proposition}{Proposition}
\newtheorem{lemma}{Lemma}

\newtheoremstyle{case}{}{}{}{}{}{:}{ }{}
\theoremstyle{case}

\title{Mixing in bipartite graphs}

\author{
  Manoj Belavadi\thanks{%
    Computer Science Unit, Indian Statistical Institute, Chennai Centre, Chennai 600029, India. Supported by NSERC grant RGPIN-2025-05846 and ANRF grant PDF/2025/005208. Email: \href{mailto:mbelavadi@isichennai.res.in}{mbelavadi@isichennai.res.in}.}
}

\date{\today}

\begin{document}
\maketitle

\begin{abstract}

Given a graph $G$, the reconfiguration graph of $k$-colorings of $G$ is a graph whose vertices are $k$-colorings of $G$ and there is an edge between two $k$-colorings if they in color on exactly one vertex. The authors of \cite{cereceda2008} proved that given a bipartite graph $G$, deciding whether $R_k(G)$ is connected, for $k$ = 3, is co-NP-complete and left open the case for $k\ge 4$. In this short note we prove that the decision problem is co-NP-hard when $k\ge 4$.

\end{abstract}

\section{Introduction}

Let $G$ be a finite simple graph with vertex-set $V(G)$ and an edge-set $E(G)$. A graph is said to be \emph{connected} if there exists a path between every pair of distinct vertices of the graph. For a positive integer $k$, a $k$-coloring of $G$ is a mapping from $V(G)$ to a set of colors $[k]$ such that no pair of adjacent vertices receive the same color. We say that $G$ is $k$-colorable if it admits a $k$-coloring, and the \emph{chromatic number} of $G$, denoted $\chi(G)$, is the minimum number of colors required to color $G$. The \emph{reconfiguration graph of the $k$-colorings}, denoted $R_k(G)$, is the graph whose vertices are the $k$-colorings of $G$ and two colorings are adjacent in $R_k(G)$ if they differ in color on exactly one vertex. A graph $G$ is said to be $k$-\emph{mixing} if $R_{k}(G)$ is connected. 

The problem of deciding whether there exists a path between two colorings in $R_k(G)$ is PSPACE-complete for $k > 3$ \cite{Bonsma2009}, and can be decided in polynomial time for $k\leq 3$ \cite{cereceda2008}. The problem remains PSPACE-complete for graph classes with bounded treewidth or bounded bandwidth \cite{Wrochna}. In \cite{cereceda2008}, Cereceda, van den Heuvel and Johnson proved that deciding whether an arbitrary bipartite graph is $k$-mixing when $k$ = 3 is co-NP-complete and they left the case open when $k\ge 4$.

\section{Complexity}

\begin{lemma}[Renaming Lemma \cite{bonamy2018}]
    Let $\alpha$ and $\beta$ be any two $\chi(G)$-colorings of $G$. For all $\ell> \chi(G)$, there is a path between $\alpha$ and $\beta$ in $R_{\ell}(G)$ where each vertex is recolored at most twice.
\end{lemma}

\begin{theorem}[\cite{cereceda2008}]\label{thm:k=3}
    Given an arbitrary bipartite graph $G$, deciding whether $R_3(G)$ is connected is co-NP-complete.
\end{theorem}

\begin{proposition}\label{prop:k-1}
    Let $G$ be a bipartite graph and let $k\ge 3$. Suppose from any arbitrary $k$-coloring of $G$ there is a path to a $(k-1)$-coloring of $G$ in $R_{k}(G)$, then $G$ is $k$-mixing.
\end{proposition}
\begin{proof}
    Let $G$ be a bipartite graph with partition of vertex-set into $A$, $B$, and let $k\ge 3$. Let $\alpha$ be an arbitrary $k$-coloring of $G$. From the Renaming Lemma, it is sufficient to prove that there is a path between $\alpha$ and some 2-coloring of $G$ in $R_{k}(G)$. From the hypothesis, there is a path from $\alpha$ to some $(k-1)$-coloring of $G$, say $\beta$. Therefore, it is sufficient to prove that there is a path from $\beta$ to a $2$-coloring of $G$ in $R_{k}(G)$.

    Without loss of generality, assume $\beta$ uses the colors from the set $[k-1]$ and the color $k$ does not appear on any vertex. We recolor each vertex, one at a time, in $A$ with color $k$, and recolor each vertex, one at a time, in $B$ with color $1$. We reach a 2-coloring of $G$ and we are done.
\end{proof}

\begin{theorem}\label{thm:main}
    For all $k\ge 4$, given an arbitrary bipartite graph $H$ deciding whether $H$ is $k$-mixing is co-NP-hard.
\end{theorem}
\begin{proof}
    Let $G$ be an arbitrary bipartite graph with partition of vertex-set into $A$, $B$. We construct a graph $H$ such that $H$ is $k$-mixing if and only if $G$ is $(k-1)$-mixing; then the result follows from Theorem \ref{thm:k=3} using induction on $k$. Let $H$ be a graph obtained from $G$ by adding two vertices $a'$ and $b'$ such that $\{a'\}$ is complete to $B$ and $\{b'\}$ is complete to $B$. We claim that $R_{k}(H)$ is connected if and only if $R_{k-1}(G)$ is connected. 

    First, suppose that $R_{k}(H)$ is connected; we will show that $R_{k-1}(G)$ is connected. Let $\alpha$ be any $(k-1)$-coloring of $G$ with colors in $[k-1]$. From Proposition \ref{prop:k-1}, it is sufficient to prove that there is a path between $\alpha$ and some $(k-2)$-coloring of $G$ in $R_{k-1}(G)$. We extend the coloring $\alpha$ of $G$ to graph $H$ by coloring both vertices $a'$ and $b'$ with color $k$, and call this coloring $\alpha'$. Note that $\alpha'$ is a $k$-coloring of $H$. Since $R_{k}(H)$ is connected, there is a $(k-1)$-coloring of $H$ $\psi'$ which is closest to $\alpha'$ in $R_{k}(H)$. So there is a sequence of recoloring steps between $\alpha'$ and $\psi'$ where one vertex is recolored at a time using at most $k$ colors. By restricting this sequence of recoloring steps to the vertices of $G$, we get a sequence of recoloring steps between $\alpha$ and a $(k-2)$-coloring $\psi$ of $G$ where one vertex is recolored at a time using at most $k-1$ colors. From Proposition \ref{prop:k-1}, this implies that $R_{k-1}(G)$ is connected.

    Now we will show that if $R_{k-1}(G)$ is connected then $R_{k}(H)$ is connected. Consider any $k$-coloring $\alpha'$ of $H$. From Proposition \ref{prop:k-1}, it is sufficient to prove that there is a path between $\alpha'$ and some $(k-1)$-coloring of $H$ in $R_{k}(H)$. Suppose $\alpha'(a') \neq \alpha'(b')$. Since $a'$ is complete to $B$ and $b'$ is complete to $A$, there are no vertices in $B'$ colored $\alpha'(a')$ and there are no vertices in $A'$ colored $\alpha'(b')$. Starting from $\alpha'$, recolor each vertex of $A$ with color $\alpha'(a')$ and recolor each vertex of $B$ with color $\alpha'(b')$. We reach a 2-coloring of $H$ and we are done. So we assume that $\alpha'(a') = \alpha'(b') = k$ (say). Let $\alpha$ denote the restriction of $\alpha'$ on $V(G)$. Note that $\alpha$ is a $(k-1)$-coloring of $G$ which uses the colors in $[k-1]$. Since $R_{k-1}(G)$ is connected, there is a recoloring sequence from $\alpha$ to some $(k-2)$-coloring of $G$, say $\beta$, in $R_{k-1}(G)$. Then we can conclude that the same recoloring sequence when applied on the vertices of $H$ represents a recoloring sequence from $\alpha'$ to a $(k-1)$-coloring $\beta'$ of $H$ in $R_{k}(H)$, where $\beta'(v) = \beta(v)$ when $v\notin \{a', b'\}$ and $\beta'(v) = \alpha'(a')$ when $v\in \{a',b'\}$. Hence, from Proposition \ref{prop:k-1}, we conclude that $R_{k}(H)$ is connected. 
\end{proof}

\section*{Declaration}

No LLM or generative AI was used in the preparation of this article.

\end{document}